\documentclass[aps,prl,reprint,superscriptaddress,nofootinbib,longbibliography]{revtex4-2}
\usepackage[T1]{fontenc}
\usepackage{lmodern}
\usepackage{tikz}
\usetikzlibrary{arrows.meta}
\usepackage{amsmath,amssymb,amsthm,mathtools,bm,mathrsfs}
\usepackage{booktabs,xcolor,array,microtype,graphicx}
\usepackage[colorlinks=true,allcolors=black,allbordercolors=black]{hyperref}
\newcommand{\vac}{\varnothing}
\newcommand{\dd}{\mathrm d}
\newcommand{\cR}{\mathcal R}
\newcommand{\cM}{\mathcal M}
\newcommand{\Y}{\mathbf{Y}}
\newcommand{\W}{\mathbf{W}}

\newcommand{\U}{\boldsymbol{\mathsf u}}
\newcommand{\I}{\boldsymbol I}
\newcommand{\K}{\mathcal K}
\newcommand{\Qop}{\mathcal Q}
\newcommand{\ad}{\operatorname{ad}}
\newcommand{\Res}{\operatorname*{Res}}
\newcommand{\Scr}{\mathcal B_{\rm DF}}
\newcommand{\ZH}{Z_{\rm H}}
\newcommand{\Block}{\mathcal F_{\mathcal C}}
\newcommand{\Jq}{\mathcal J}
\newcommand{\Jdual}{\overline{\mathcal J}}
\newcommand{\qinst}{\mathfrak q}

\newtheorem{theorem}{Theorem}
\hypersetup{pdftitle={Ward Identity for Screening Integrals and Individual Instanton Weights in Four and Five Dimensions},pdfauthor={Le-Feng Chen, Qing-Jie Yuan, Bitao Wang, Kilar Zhang}}
\begin{document}

\title{Ward Identity for Screening Integrals and Individual Instanton Weights\\ in Four and Five Dimensions}
\author{Le-Feng Chen}
\email{clf1@hnu.edu.cn}
\affiliation{School of Physics and Electronics, Hunan University, Changsha 410082, China}
\author{Qing-Jie Yuan}
\email{qingjie.yuan.work@gmail.com}
\affiliation{Department of Physics and Astronomy, Uppsala University, Box 516, SE-75120 Uppsala, Sweden}
\author{Bitao Wang}
\email[Corresponding author: ]{bitao.wang@hnu.edu.cn}
\affiliation{School of Physics and Electronics, Hunan University, Changsha 410082, China}
\author{Kilar Zhang}
\email[Corresponding author: ]{kilar@shu.edu.cn}
\affiliation{Department of Physics and Institute for Quantum Science and Technology, Shanghai University, Shanghai 200444, China}
\affiliation{Shanghai Key Lab for Astrophysics, Shanghai 200234, China}
\affiliation{Shanghai Key Laboratory of High Temperature Superconductors, Shanghai 200444, China}
\begin{abstract}
The weight of each fixed point in the five-dimensional $U(N)$ instanton partition function with $2N$ flavors is fixed by screening averages of one generalized Macdonald polynomial. We prove a Ward identity for the integrand: at balanced charges two source operators acting on it differ by total $q$-differences. The integrated identity has a unique solution, a product of mass factors. Independent of the known factorized matrix elements methods, the Pieri coefficients and norms it requires follow from commutation relations. The four-dimensional limit gives Selberg averages of generalized Jack polynomials. This offers a proof for the four-point AGT correspondence in four and five dimensions.
\end{abstract}
\maketitle

\emph{Introduction.}---Localization writes the instanton partition function of $U(N)$ gauge theory as a sum over fixed points labeled by $N$ Young diagrams {\thinmuskip=2mu $\Y=(Y^1,\ldots,Y^N)$}~\cite{NekrasovInstanton,NekrasovOkounkov}. By the Alday--Gaiotto--Tachikawa correspondence~\cite{AGT,Wyllard,AGTReview} the sum for $2N$ flavors is a four-point conformal block of the $W_N$ algebra, and in five dimensions a block of its $q$-deformation~\cite{AwataYamada,AY,AHS}. In the free-field representation this block is an integral over screening variables~\cite{DFIntegralDiscriminants,ItoyamaOota,ScreenedOPE}. An intermediate basis of generalized Jack or Macdonald polynomials~\cite{AFLT,FLintegrable,Zenkevich,MorozovZen} splits it into terms that should match the fixed points one by one. The match requires the average of a single polynomial over all screening variables to be a product of mass factors, Eq.~\eqref{avres} below.

Several forms of this statement are known. For two colors it was proposed and tested by Zenkevich~\cite{Zenkevich}, and in four dimensions it follows from a Selberg recursion~\cite{MorozovSmirnov,CZ}. Schur averages are available at $\beta=1$~\cite{MZ,DirectBetaOne,Shen4,Shen5}, and three-color Jack averages were tested at low order~\cite{MMZthree}. For general $N$ and generic $(q,t)$, Fukuda, Ohkubo, and Shiraishi (FOS) proved that the matrix elements of an intertwiner of the quantum toroidal algebra between generalized Macdonald states factorize~\cite{FOS}, see also~\cite{Negut,NegutSurf} by Negu\c{t}. These lead to the Pieri rule derived by Bourgine, Cassia, and Stoyan (BCS)~\cite{BCS}. 
Superintegrability has been proposed as the origin of the Nekrasov expansion~\cite{MMsuper}, and Ward identities, $q$-Virasoro constraints, and $W$-representations determine related matrix models after integration~\cite{Network,AwataDIM,qConstraints,LWYZW,CM,LWYZ}.

In this Letter we establish a Ward identity for the integrand. First, at balanced charges two source operators applied to the integrand differ by total $q$-differences of explicit rational multiples, Eq.~\eqref{ward}. Each screening shift pairs the two poles that one variable creates on adjacent layers. The poles at the external vertex are recorded by a single auxiliary partition with at most $N$ boxes, whatever the instanton number. Second, the integrated identity is an operator equation with a unique solution, which gives Eq.~\eqref{avres}. Third, the Pieri coefficients and norms needed to expand the solution follow from commutation relations of the algebra. 
The fixed-point weights~\eqref{inst} are thus obtained independently from the factorized matrix elements of FOS or the Pieri rule of BCS. 
Finally, the four-dimensional limit evaluates Selberg averages of one generalized Jack polynomial on the $A_{N-1}$ chain at arbitrary $\beta$. A companion paper~\cite{RankReduction} proves Eqs.~\eqref{avres} and \eqref{avres4d} by an independent method.

\emph{Screening average.}---We use the conventions of Ref.~\cite{CZ}: $a_\alpha=\mathfrak a_\alpha/\epsilon_2$ with $\sum_\alpha a_\alpha=0$, $\beta=-\epsilon_1/\epsilon_2$, $q=e^\hbar$, $t=q^\beta$, $\tau=t/q$, and $\mathsf u_\alpha=q^{a_\alpha}$, so that $\prod_\alpha\mathsf u_\alpha=1$. A box $s=(\alpha,i,j)$ of $\Y$ has weight
\begin{equation}
 \Xi_s=\mathsf u_\alpha q^{j-1}t^{1-i}=q^{\phi_s},\qquad
 \phi_s=a_\alpha+j-1-\beta(i-1).
 \label{contents}
\end{equation}
One vertex of the block carries integer screening numbers $n_1\ge\cdots\ge n_{N-1}\ge0$, with $n_0=n_N=0$, and an endpoint parameter $b=q^{-v}$. Charge balance fixes its $N$ masses,
\begin{equation}
 I_\alpha=q^{-m_\alpha}
 =\mathsf u_\alpha b^{-\delta_{\alpha1}}t^{n_\alpha-n_{\alpha-1}},
 \label{screencharge}
\end{equation}
so that $b\prod_f I_f=1$. Let $w_{r,i}$, with $1\le r<N$ and $1\le i\le n_r$, be the screening variables, $p_k^{[r]}=\sum_i w_{r,i}^k$ with $p_k^{[0]}=p_k^{[N]}=0$, $a_k(b)=(1-b^{-k})/(1-t^{-k})$, and $\varphi(x)=(x;q)_\infty$. The alphabets and the density are
\begin{align}
 X_k^{(\alpha)}&=p_k^{[\alpha-1]}-p_k^{[\alpha]}+a_k(b)\delta_{\alpha1},
 \label{alphaX}\\
 \Delta_q&=\prod_{r,i}w_{r,i}^{\lambda_{r,i}}\prod_i B_b(w_{1,i})
 \prod_r\prod_{i<j}D(w_{r,j}/w_{r,i})\notag\\
 &\hspace{6mm}\times\prod_{r=1}^{N-2}\prod_{i,j} C(w_{r+1,j}/w_{r,i}),
 \label{density}
\end{align}
with $q^{\lambda_{r,i}}=b^{\delta_{r1}}(\mathsf u_{r+1}/\mathsf u_r)t^{n_{r-1}-2i+1}$, $B_b(x)=\varphi(bx)/\varphi(x)$, $C(x)=\varphi(tx)/\varphi(x)$, and $D(x)=(1-x)\varphi(qx/t)/\varphi(tx)$. The average $\langle f\rangle=\sum\Delta_qf/\sum\Delta_q$ is a Jackson sum over the nodes $w_{r,i}=(q/b)t^{i-r}q^{k_{r,i}}$, on which $\Delta_q$ is supported at $0\le k_{r,1}\le\cdots\le k_{r,n_r}$ and $k_{r+1,i}>k_{r,i}$. We work at $0<q<t<1$ and large $b$, where the sums converge absolutely, and continue the normalized averages.

Let $P_k^{(\alpha)}$ be $N$ families of power-sum sources and $d_k=(1-t^k)/[k(1-q^k)]$. The kernel is
\begin{equation}
 \K_q(X,P)=\exp\!\sum_{k>0}d_k X_k^{\mathsf T}T_kP_k
 =\sum_{\Y} \Jq_{\Y}(X)\Jdual_{\Y}(P),
 \label{ker}
\end{equation}
where $T_k$ has unit diagonal, entries $1-\tau^k$ below it, and zeros above. The $\Jdual_{\Y}$ are generalized Macdonald functions~\cite{Zenkevich,FOS,BCS}, the eigenfunctions of the zero mode $\mathcal D$ of the positive current of the quantum toroidal (Ding--Iohara--Miki) algebra~\cite{DingIohara,Miki,NotesDIM}, which acts on the sources by Eq.~\eqref{currents}:
$\mathcal D\Jdual_{\Y}=E_{\Y}\Jdual_{\Y}$ with $E_{\Y}=\sum_\alpha\mathsf u_\alpha-(1-q)(1-t^{-1})\sum_{s\in \Y}\Xi_s$. The spectrum is simple, so each $\Jdual_{\Y}$ is fixed up to a factor, and Eq.~\eqref{ker} then defines $\Jq_{\Y}$. We normalize $\Jdual_{\Y}$ by the Pieri rule~\eqref{pieri} below. The statement to be proved is
\begin{equation}
 \boxed{F_{\Y}:=\langle\Jq_{\Y}\rangle
 =(t\mathfrak c_N)^{|\Y|}\prod_{s\in \Y}\prod_{f=1}^N\Bigl(1-\frac{I_f}{\Xi_s}\Bigr),}
 \label{avres}
\end{equation}
with $\mathfrak c_N=(-1)^{N-1}[(1-q)/(1-t)]^N$. For instance, if $\alpha>1$ and $Y^\alpha$ has more than $n_{\alpha-1}-n_\alpha$ rows, the first box of row $n_{\alpha-1}-n_\alpha+1$ has $\Xi_s=I_\alpha$. The average then vanishes, although the summand is generically nonzero at the nodes.

\emph{Ward identity.}---Besides $\mathcal D$ we use the modes of the negative current $J(z)=\sum_mJ_mz^{-m}$, Eq.~\eqref{currents}. The mode $J_0$ and iterated commutators of $J_{\pm1}$ generate a commuting family, the image of a Heisenberg subalgebra under Miki's automorphism~\cite{Miki,FiberBase}, and this family commutes with $\mathcal D$. With $\delta=(t-1)(1-q^{-1})$, the series $\Qop(z)=1+O(z)$ defined by
\begin{align}
 \frac{\Qop(-z/\tau)}{\Qop(-z)}={}&1-(1-\tau^{-1})J_0z\notag\\
 &+\sum_{k\ge2}\frac{(1-\tau^{-1})(-z)^k}{\delta^{k-1}}
 [J_1,(\ad_{J_0})^{k-2}J_{-1}]
 \label{cartan}
\end{align}
acts on $\Jdual_{\Y}$ by multiplication with
\begin{equation}
 Q_{\Y}(z)=\prod_\alpha\Bigl(1-\frac z{\mathsf u_\alpha}\Bigr)
 \prod_{s\in \Y}\frac{(1-zt/\Xi_s)(1-z/(q\Xi_s))}
 {(1-z\tau/\Xi_s)(1-z/\Xi_s)} ,
 \label{QY}
\end{equation}
as follows from the exchange relations of the algebra~\cite{Supplement}. Let $\cM=\sum_\alpha P_1^{(\alpha)}$ and define
\begin{equation}
\begin{aligned}
 H_N&=\frac{1-(-1)^N[z^N]\Qop(z)}{-\delta},\\
 \cR_{\I}&=\frac{t}{q-1}\prod_f\Bigl(1-\frac{I_f}{\delta}\ad_{J_0}\Bigr)(\cM).
\end{aligned}
 \label{HR}
\end{equation}
Thus $H_N$ is diagonal on the $\Jdual_{\Y}$, and $\cR_{\I}$ raises the degree in $P$ by one.

\begin{theorem}
Let $F=\Delta_q\K_q(X(w),P)$ and let $T_{r,i}$ replace $w_{r,i}$ by $qw_{r,i}$. At the balanced charges~\eqref{screencharge} and generic parameters,
\begin{equation}
 (H_N-\cR_{\I})F=\sum_{r,i}(T_{r,i}-1)\mathfrak F_{r,i}.
 \label{ward}
\end{equation}
At each order in $P$ the function $\mathfrak F_{r,i}/\Delta_q$ is rational in $w$. It is the product of the contact factor
\[
 B_{r,i}=\frac{1-t}{\mathsf u_{r+1}}\prod_{j\ne i}\frac{w_{r,i}-tw_{r,j}}{w_{r,i}-w_{r,j}}
 \prod_j\frac{w_{r,i}-w_{r+1,j}}{w_{r,i}-tw_{r+1,j}}
\]
and a sum over partitions $\sigma$ with fewer than $N$ boxes of Laurent polynomials times
$\varphi_\sigma=\prod_{\mu\in\sigma}\prod_i(\mu-w_{1,i})/(\mu-tw_{1,i})$, where $\mu=(t/b)t^{i'-1}q^{1-j'}$ runs over the boxes $(i',j')$ of $\sigma$.
\end{theorem}

Equation~\eqref{ward} is an identity between meromorphic functions of continuous $w$. The operators act on the sources only, and the charges enter through Eq.~\eqref{screencharge}. The proof and the construction of $\mathfrak F_{r,i}$ are given in the Supplemental Material (SM)~\cite{Supplement}. Its three steps are as follows.

\begin{figure}[tb]
\centering
\begin{tikzpicture}[x=1cm,y=1cm,font=\footnotesize,
  pathA/.style={-{Stealth[length=4pt]},line width=.8pt,blue!65!black},
  pathB/.style={-{Stealth[length=4pt]},line width=.8pt,densely dashed,orange!80!black}]
 \def\sqbox#1#2#3{\draw[fill=#3,line width=.5pt] (#1,#2) rectangle ++(.32,.32);}
 \begin{scope}[yshift=2.85cm]
  \node[anchor=west] at (-0.2,0.80) {(a)};
  \draw[-{Stealth[length=4pt]},line width=.5pt] (0.5,0)--(8.0,0) node[above left] {$|z|$};
  \node[circle,draw,fill=black,minimum size=5pt,inner sep=0pt] (A) at (1.7,0) {};
  \node[circle,draw,fill=white,minimum size=5pt,inner sep=0pt] (B) at (4.2,0) {};
  \node[draw,fill=black!20,minimum size=5pt,inner sep=0pt] at (6.6,0) {};
  \node[below=3pt,align=center] at (1.7,0) {$\nu^A=q\nu^B$\\residue $-T_{r,i}\psi$};
  \node[below=3pt,align=center] at (4.2,0) {$\nu^B=\tau^rw_{r,i}$\\residue $\psi$};
  \node[below=3pt,align=center] at (6.6,0) {$\lambda=t/b$\\fixed pole};
  \draw[-{Stealth[length=4pt]},line width=.7pt] (B) to[bend right=40] node[above] {$T_{r,i}\colon w_{r,i}\mapsto qw_{r,i}$} (A);
 \end{scope}
 \node[anchor=west] at (-0.2,0.95) {(b)};
 \node at (0.35,0) {$\vac$};
 \draw[-{Stealth[length=4pt]},line width=.7pt] (.59,0)--node[above]{$\lambda$}(1.45,0);
 \sqbox{1.6}{-.16}{black!10}
 \sqbox{3.80}{.62}{black!10}
 \sqbox{4.12}{.62}{blue!25}
 \sqbox{3.96}{-.78}{black!10}
 \sqbox{3.96}{-1.10}{orange!40}
 \sqbox{6.20}{0}{black!10}
 \sqbox{6.52}{0}{blue!25}
 \sqbox{6.20}{-.32}{orange!40}
 \draw[pathA] (2.06,.10)--node[above,text=black]{$\lambda/q$}(3.65,.76);
 \draw[pathB] (4.59,.76)--node[above,text=black]{$t\lambda$}(6.05,.19);
 \draw[pathB] (2.06,-.10)--node[below,text=black]{$t\lambda$}(3.81,-.76);
 \draw[pathA] (4.43,-.76)--node[below,text=black]{$\lambda/q$}(6.05,-.19);
 \node[anchor=west] at (6.99,0){$(2,1)$};
\end{tikzpicture}
\caption{(a) Poles in $z$ of $J(z)F$, ordered by modulus. One screening variable $w_{r,i}$ creates two poles. Its shift $T_{r,i}$ maps $\nu^B$ to $\nu^A$, and the two residues add up to a total difference. The pole at $\lambda$ does not move. (b) Successive residues at fixed poles fill an auxiliary partition $\sigma$. A solid (dashed) arrow adds the box at $\lambda/q$ ($t\lambda$). Different histories leave the same function of the screening variables.}
\label{fig:paths}
\end{figure}
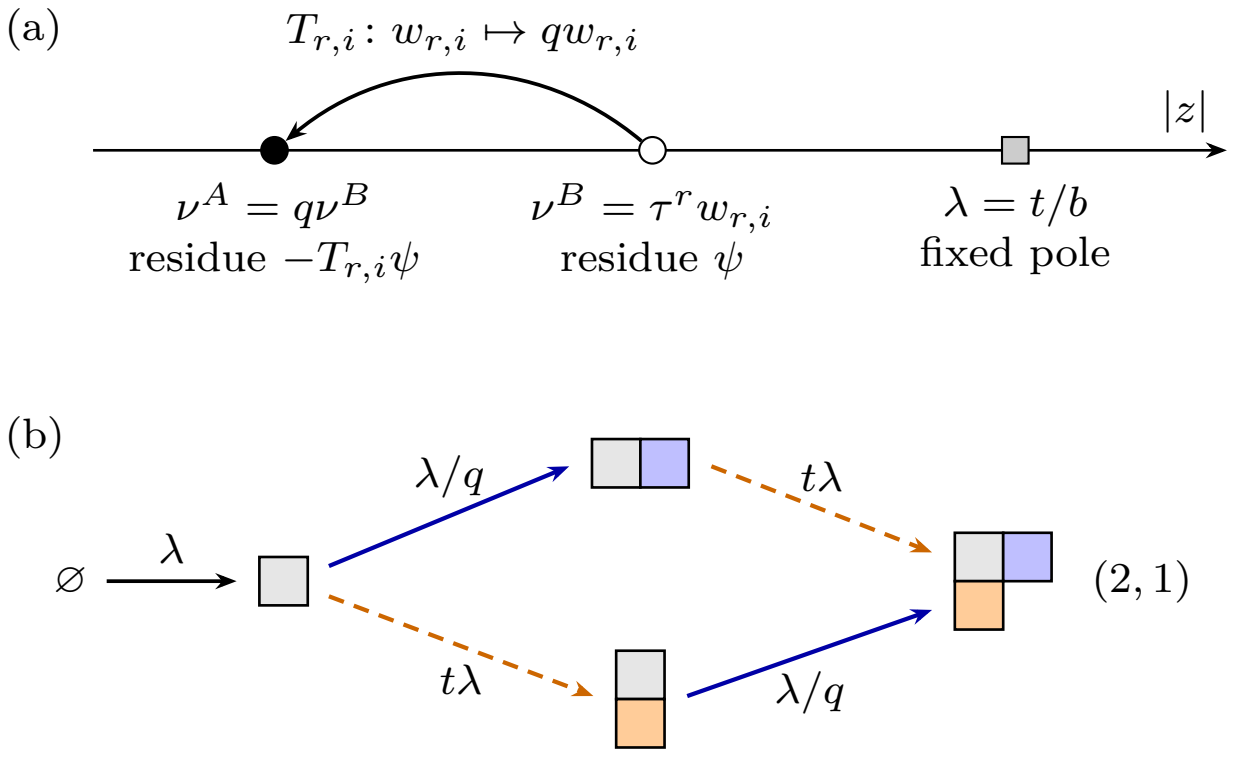

\emph{Moving poles.}---At each order in $P$, $J(z)F/F$ is a rational function of $z$, and $J_mF$ is the sum of the finite residues of $z^mJ(z)F\,\dd z/z$. A variable $w=w_{r,i}$ enters the alphabets $r$ and $r+1$ with opposite signs. It creates poles at $\nu^A=t\tau^{r-1}w$ and $\nu^B=\tau^rw$, with $\nu^A=q\nu^B$ [Fig.~\ref{fig:paths}(a)]. The residue at $\nu^B$ is $\psi=(\nu^B)^mB_{r,i}E_{r+1}(\nu^B)F$, with the exponential $E_\alpha$ of Eq.~\eqref{currents}. At balanced charges the ratio $T_{r,i}\Delta_q/\Delta_q$ makes the residue at $\nu^A$ equal to $-T_{r,i}\psi$. The pair therefore contributes $(1-T_{r,i})\psi$, as for the screening currents of the deformed $W_N$ algebra~\cite{SKAO,AKOS,FOS}. Later source operators commute with $T_{r,i}$.

\emph{Fixed poles.}---The term $a_k(b)$ in Eq.~\eqref{alphaX} gives one more pole, at $\lambda=t/b$, which no shift moves. Its residue multiplies $F$ by $E_1(\lambda)$ and by $\prod_i(\lambda-w_{1,i})/(\lambda-tw_{1,i})$. For the next current the exponential cancels the pole at $\lambda$ and creates poles at $t\lambda$ and $\lambda/q$. Iteration places the residues on the boxes $\mu_{ij}=\lambda t^{i-1}q^{1-j}$ of an auxiliary partition $\sigma$ [Fig.~\ref{fig:paths}(b)]. Histories that end at the same $\sigma$ give the same function $|\sigma\rangle$ of $w$ and $P$. Since $H_N$ and $\cR_{\I}$ contain at most $N$ currents, $|\sigma|\le N$ for every instanton label.

\emph{Cancellation.}---Modulo the recorded differences, $H_NF$ and $\cR_{\I}F$ are combinations of the $|\sigma\rangle$. For $H_N$ the coefficients follow from the ordinary Macdonald Pieri rule on the auxiliary partitions~\cite{MacdonaldBook}. For $\cR_{\I}$ they follow from the Cayley--Hamilton theorem for the matrix that propagates the masses, whose eigenvalues are $\delta/I_f$. The two sets agree for each $\sigma$ (End Matter). Charge balance is used twice, for the pairing of moving poles and for the constant terms.

\emph{Example.}---Take $N=2$ and one screening variable $w$. Then $X^{(1)}_k=a_k(b)-w^k$, $X^{(2)}_k=w^k$, $\Delta_q=w^\lambda\varphi(bw)/\varphi(w)$ with $q^\lambda=b\mathsf u_2/(t\mathsf u_1)$, and the nodes are $w=q^{k+1}/b$. For the label with one box $s$ in color $\alpha$, with $\Xi_s=\mathsf u_\alpha$,
\begin{equation}
 \Delta_q\,(\Jq_s-F_s)=(T-1)\Bigl[\mathfrak c_2(1-t)\frac{I_1}{\Xi_s}
 \Bigl(1-\frac{bw}{q}\Bigr)\Delta_q\Bigr].
 \label{example}
\end{equation}
Here $\Jq_s=-\mathfrak c_2(1-t)[(1-\varrho)a_1(b)-(\tau-\varrho)w]$ for $\alpha=1$ and $\Jq_s=-\mathfrak c_2(1-t)(1-\tau/\varrho)w$ for $\alpha=2$, with $\varrho=\mathsf u_2/\mathsf u_1$. The function under the difference vanishes at the first node $w=q/b$ and decays as $k\to\infty$. The left side therefore sums to zero, although generically none of its terms vanishes. For $|\Y|=d$ the constant $\mathfrak c_2(1-t)I_1/\Xi_s$ is replaced by a polynomial of degree $d-1$ in $w$, fixed by a triangular recursion, and this is the only rational primitive. With several variables the primitives are not unique. For $N=3$ and $n_1=n_2=1$, one box in color two has $\Xi_s=I_2$, so that $F_s=0$. With $v_i=w_{i,1}$ and $r=\mathsf u_3/\mathsf u_2$ the insertion is proportional to the left side of
\[
 \Delta_q\Bigl(v_1-\frac{\tau-r}{1-r}v_2\Bigr)
 =(1-T_{2,1})\frac{\Delta_q\,(v_1-\tau v_2)}{1-r}.
\]
The function under the difference vanishes at the first node $v_2=v_1/\tau$ and, for $|r|<1$, as $v_2\to0$. A tuned mass thus removes a term whose summand is generically nonzero at every node. We tested Eq.~\eqref{ward} in this form, without any eigenbasis, for six choices of $N$ and of the screening numbers at low orders in $P$~\cite{Supplement}.

\emph{From the identity to the weights.}---For $0<q<t<1$, large $b$, and $\lambda_{r,i}>2$, the sum of Eq.~\eqref{ward} over the integer lattice converges absolutely. The $\mathfrak F_{r,i}$ are supported at $k_{a,j}\ge1-N$, so each difference sums to zero after reindexing, and the left side is supported on the original nodes. Hence
\begin{equation}
 H_N\langle\K_q\rangle=\cR_{\I}\langle\K_q\rangle .
 \label{opeq}
\end{equation}
The eigenvalues of $H_N$ are nonzero in positive degree (see below) and $\cR_{\I}$ raises the degree. Equation~\eqref{opeq} and $\langle\K_q\rangle=1+O(P)$ therefore determine $\langle\K_q\rangle$.

To expand the solution we need $\cM$ in the eigenbasis. Let $\mathcal D^-=\sum_\alpha\tau^{\alpha-1}\partial/\partial P_1^{(\alpha)}$ and $g=1-t^{-1}$. The currents obey
\begin{equation}
\begin{aligned}
 [\mathcal D,[J_0,\cM]]&=-(1-q)g\delta\,\cM,\\
 [\mathcal D,[J_0,\mathcal D^-]]&=-(1-q)g\delta\,\mathcal D^-,\\
 [\mathcal D^-,\cM]&=\textstyle\sum_{j=0}^{N-1}\tau^j,\qquad
 [\mathcal D^-,J_m]=-g\tau J_{m+1}.
\end{aligned}
 \label{comm}
\end{equation}
The eigenvalue of $J_0$ is $j_{\Y}=\sum_\alpha\mathsf u_\alpha^{-1}+\delta\sum_{s\in \Y}\Xi_s^{-1}$. Since $E_{\Y}$ and $j_{\Y}$ are sums over boxes, the first two relations allow $\cM$ and $\mathcal D^-$ to connect $\Y$ only to labels with one box added or removed. Let $M_s(\Y)$ and $\theta_s(\Y)$ be their coefficients between $\Y$ and $\Y+s$. For the addable and removable boxes $A(\Y)$ and $R(\Y)$ put~\cite{BFMZZ}
\begin{equation}
 y_{\Y}(z)=\frac{\prod_{s\in A(\Y)}(1-\Xi_s/z)}
 {\prod_{s\in R(\Y)}(1-\Xi_s/(\tau z))},\quad
 \omega_s(\Y)=\frac{y_{\Y}(\Xi_s/\tau)}{1-\tau},
 \label{ydef}
\end{equation}
so that $Q_{\Y}(z)=(-z)^Ny_{\Y}(z)$. The diagonal elements of Eqs.~\eqref{cartan} and \eqref{comm} express the partial fractions of $y_{\Y}(-z/\tau)/y_{\Y}(-z)$ through the products $M_s\theta_s$. This gives
\begin{equation}
 M_s(\Y)\,\theta_s(\Y)=\omega_s(\Y)/y'_{\Y}(\Xi_s),
 \label{edge}
\end{equation}
where $y'_{\Y}(\Xi_s)$ is the value of $y_{\Y}(z)/(1-\Xi_s/z)$ at $z=\Xi_s$. These products do not depend on the normalization of the eigenvectors. The off-diagonal elements of $[\mathcal D^-,\cM]$ show in addition that the eigenvectors can be normalized, uniquely with $\Jdual_\vac=1$, such that
\begin{equation}
 \cM\Jdual_{\W}=(q-1)\mathfrak c_N\sum_{s\in A(\W)}\omega_s(\W)\Jdual_{\W+s}.
 \label{pieri}
\end{equation}
This is the normalization used in Eqs.~\eqref{ker} and \eqref{avres}. The rule has the form of the action of the algebra in its vertical representation~\cite{FT,FFJMM}. BCS identified that representation with the present module, and obtained Eq.~\eqref{pieri} for explicit multiples of monic polynomials, Eq.~\eqref{monic}, from the FOS matrix elements.

Now compare the coefficients of $\Jdual_{\Y}$ in Eq.~\eqref{opeq}. On the edge from $\W$ to $\W+s$ each $\ad_{J_0}$ gives $\delta/\Xi_s$, so $\cR_{\I}$ inserts $\prod_f(1-I_f/\Xi_s)$. The residue theorem for $y_{\Y}(z)\,\dd z/z$ gives the eigenvalue $h_N(\Y)=\sum_{s\in R(\Y)}\omega_s(\Y-s)$ of $H_N$. Therefore
\begin{equation}
 h_N(\Y)F_{\Y}=t\mathfrak c_N\!\!\sum_{s\in R(\Y)}\!\!\omega_s(\Y-s)
 \prod_f\Bigl(1-\frac{I_f}{\Xi_s}\Bigr)F_{\Y-s}.
 \label{recursion}
\end{equation}
The product~\eqref{avres} solves this recursion term by term, and $h_N(\Y)\ne0$ for $\Y\ne\vac$~\cite{Supplement}. This proves Eq.~\eqref{avres}.

The gauge theory requires two vertices. They have spectra $\U$ and $\mathsf R\U$, where $\mathsf R$ reverses the colors, charges $\I^\pm$, and endpoints $b_\pm$, and they are coupled by $\K_q(\Lambda\cdot X^+,\mathsf RX^-)$ with $(\Lambda\cdot X)_k=\Lambda^kX_k$. Under the kernel, $\mathcal D$ is transposed into its color-reversed copy and $\mathcal D^-$ into multiplication by $d_1\sum_\alpha X_1^{(\alpha)}$. Hence $\Jdual_{\Y}(\mathsf RX|\U)=\Jq_{\mathsf R\Y}(X|\mathsf R\U)/n_{\Y}$, and Eqs.~\eqref{edge} and \eqref{pieri} fix the norm,
\begin{equation}
 n_{\Y}=\mathfrak c_N^{2|\Y|}q^{|\Y|}\prod_{\alpha,\rho}
 \widetilde N_{Y^\alpha,Y^\rho}(\mathsf u_\alpha/\mathsf u_\rho),
 \label{norm}
\end{equation}
with the Nekrasov factors of Eq.~\eqref{nekdef}. The double average is $\Scr^{q,t}(\Lambda)=\sum_{\Y}\Lambda^{|\Y|}F_{\Y}^+F_{\mathsf R\Y}^-/n_{\Y}$, which does not depend on the normalization of the eigenvectors. With $V_{\Y}=\prod_{\alpha,\rho}N_{Y^\alpha,Y^\rho}(\mathsf u_\alpha/\mathsf u_\rho)$ it becomes
\begin{equation}
\begin{aligned}
 \Scr^{q,t}(\Lambda)&=\sum_{\Y}\frac{\qinst^{|\Y|}}{V_{\Y}}
 \prod_{s\in \Y}\prod_f\Bigl(1-\frac{I_f^+}{\Xi_s}\Bigr)\Bigl(1-\frac{\Xi_s}{I_f^-}\Bigr),\\
 \qinst&=\Lambda t\tau^{1-N}/b_- .
\end{aligned}
\label{inst}
\end{equation}
Each term is the contribution of the fixed point $\Y$ to the instanton partition function of the $U(N)$ theory with $N$ flavors of each orientation~\cite{NekrasovInstanton,FlumePoghossian}. A term with $I_f^+=\Xi_s$ for one of its boxes vanishes on its own. No step of this derivation uses the factorized matrix elements. Its input from the algebra is the Fock representation, the commutation relations, and Miki's automorphism.

\emph{Conformal block.}---The kernel contains a Heisenberg factor $\ZH$ with $\log\ZH=\sum_{k>0}d_k\Lambda^ka_k(b_+)a_k(b_-)/S_N(\tau^k)$ and $S_N(r)=1+r+\cdots+r^{N-1}$. The normalized block is $\Block^{q,t}=\Scr^{q,t}/\ZH$. We identify it with the block of the deformed $W_N$ algebra with the two semi-degenerate vertex operators of Awata and Yamada~\cite{AY} as follows. After restoring the free boson, we verify on the screening lattice the exchange relation $(1-x/z)X^{(d)}_{y'}(z)\mathcal V=(1-\tau^dx/z)\mathcal VX^{(d)}_y(z)$ that defines the intertwiner of the fused currents $X^{(d)}$, $1\le d\le N$~\cite{FOS}. The verification includes the collisions of poles at nodes of zero density. The relation determines the vertex and its descendants level by level, and sewing two vertices with the inverse pairing reproduces $\Block^{q,t}$ independently of Eq.~\eqref{inst}~\cite{Supplement}.

\emph{Four-dimensional limit.}---Let $\hbar\to0^-$ at fixed screening numbers. For $0<\beta<1$, $\lambda_{r,i}>2$, and $v\ge0$ or $v=-\beta$, the Jackson sums tend to Selberg integrals over a weighted real chain of $A_{N-1}$ type~\cite{Warnaar,MimachiYoshidaCycles}. The SM gives the estimates near collisions and endpoints. In the Jack limit $J_{\Y}=\lim_{\hbar\to0}\hbar^{-N|\Y|}\Jq_{\Y}$~\cite{Ohkubo,StanleyJack}, and $1-I_f/\Xi_s=\hbar(\phi_s+m_f)+O(\hbar^2)$. Equation~\eqref{avres} then gives the Selberg average
\begin{equation}
 \langle J_{\Y}\rangle_S=
 \left[\frac{(-1)^{N-1}}{\beta^N}\right]^{|\Y|}
 \prod_{s\in \Y}\prod_f(\phi_s+m_f).
 \label{avres4d}
\end{equation}
For $N=2$ this is the formula of Refs.~\cite{MorozovSmirnov,CZ}, and for $N=3$ it was tested at low order~\cite{MMZthree}. For $N\ge3$ the only other proof we are aware of is that of the companion paper~\cite{RankReduction}. The $A_{N-1}$ Selberg integrals evaluated so far contain products of ordinary Jack polynomials~\cite{Warnaar,AFLTSelberg}, or Schur functions at $\beta=1$~\cite{MZ,Shen4}, and $J_{\Y}$ is not such a product. Sewing as above gives $\Scr(\Lambda)=Z^{U(N)}_{\rm inst}(\Lambda)$ and $\Block(\Lambda)=(1-\Lambda)^{v_+v_-/(N\beta)}\Scr(\Lambda)$.

\emph{Discussion.}--- We have established a Ward identity for the screening integrand at arbitrary rank, revealing how the averages of generalized Macdonald polynomials factorize into products of mass factors. Screening residues arising from adjacent current components pair into total $q$-differences, while the fixed poles generated by the external vertex are encoded by auxiliary Young diagrams with at most $N$ boxes, whose contributions cancel diagram by diagram. This reduces
the endpoint calculation at arbitrary instanton number to a finite sum over auxiliary Young diagrams.

Using the commutation relations of the Ding--Iohara--Miki algebra, we further establish a connection between the Cartan spectrum and the one-box Pieri coefficients and determine the norms of generalized Macdonald polynomials. Combining the integral recursion with the Cauchy identity, we recover the five-dimensional Nekrasov instanton weights term by term. The four-dimensional limit yields a product formula for the Selberg averages of generalized Jack polynomials at generic $\beta$, completing a direct integral proof of the four-point
AGT correspondence in four and five dimensions.

For the future work, it would be interesting to relate Eq.~\eqref{opeq} to the nonperturbative Dyson--Schwinger equations and $qq$-characters~\cite{NekrasovQQ,BFMZZ}, the intertwining relations behind the rank reduction of Ref.~\cite{RankReduction}, the Lax operators recently constructed for generalized Macdonald functions~\cite{Mickler},  circular quivers~\cite{MMScircular} and elliptic Selberg integrals~\cite{ARWelliptic}.

\begin{acknowledgments}
\emph{Acknowledgments.}---%
The authors thank Jean-Emile Bourgine for helpful discussions. 
Generative AI tools assist the writing, literature research, coding and analytic checking. K.Z. (Hong Zhang) is supported by a classified fund from Shanghai Municipality.
\end{acknowledgments}

\appendix
\setcounter{equation}{0}
\renewcommand{\theequation}{A\arabic{equation}}
\section*{End Matter}
\emph{Appendix A: Currents and normalization.}---Write $\partial_{i,k}=\partial/\partial P_k^{(i)}$ and $(T_kP_k)_i=P_k^{(i)}+(1-\tau^k)\sum_{h<i}P_k^{(h)}$. The two currents are
\begin{equation}
\begin{aligned}
 X^+(z)&=\sum_i\mathsf u_i\,
 e^{\sum_k\frac{1-t^{-k}}{k}(T_kP_k)_iz^k}\,
 e^{-\sum_k(1-q^k)z^{-k}\partial_{i,k}},\\
 J(z)&=\sum_\alpha\mathsf u_\alpha^{-1}E_\alpha(z)\,
 e^{\sum_k(1-q^k)z^{-k}\eta_{\alpha,k}},\\
 \eta_{\alpha,k}&=\tau^{(\alpha-1)k}\partial_{\alpha,k}
 +(1-\tau^{-k})\sum_{\nu>\alpha}\tau^{(\nu-1)k}\partial_{\nu,k},
\end{aligned}
 \label{currents}
\end{equation}
with $E_\alpha(z)=\exp[-\sum_k\frac{1-t^{-k}}{k}\tau^{(2-\alpha)k}P_k^{(\alpha)}z^k]$ and sums over $k\ge1$. The zero mode $\mathcal D$ is the coefficient of $z^0$ in $X^+(z)$. It is triangular with respect to transfers of degree to earlier colors, and its diagonal part is a sum of ordinary Macdonald operators. Its monic eigenfunction $P_Y$ has leading term $\prod_\alpha P_{Y^\alpha}(P^{(\alpha)})$ with ordinary Macdonald polynomials $P_\lambda$~\cite{MacdonaldBook}. Reversing the order of colors, spectra, diagrams, and alphabets gives $P_Y^{\rm op}$. With the Pieri rule and Cauchy identity of BCS~\cite{BCS}, the normalization~\eqref{pieri} is
\begin{equation}
 \Jdual_Y=\mathfrak c_N^{-|Y|}\frac{s_Yb_Y}{C_Y}P_Y,\qquad
 \Jq_Y=\mathfrak c_N^{|Y|}\frac{C_Y}{s_Y}P_Y^{\rm op}.
 \label{monic}
\end{equation}
Here $C_Y=\prod_{\alpha<\rho}\widetilde N_{Y^\rho,Y^\alpha}(\mathsf u_\rho/\mathsf u_\alpha)$, and with the arm $a(s)$ and leg $\ell(s)$ of $s=(\alpha,i,j)$ in $Y^\alpha$,
\[
 s_Y=\prod_{s\in Y}\frac{-q^{j-1}}{1-q^{a(s)}t^{\ell(s)+1}},\quad
 b_Y=\prod_{s\in Y}\frac{1-q^{a(s)}t^{\ell(s)+1}}{1-q^{a(s)+1}t^{\ell(s)}} .
\]
For $a_\mu(i,j)=\mu_i-j$ and $\ell_\lambda(i,j)=\lambda'_j-i$ the Nekrasov factors are
\begin{equation}
\begin{aligned}
 N_{\lambda,\mu}(x)
 &=\prod_{s\in\lambda}(1-xt^{-\ell_\lambda(s)-1}q^{-a_\mu(s)})\\
 &\quad\times\prod_{s\in\mu}(1-xt^{\ell_\mu(s)}q^{a_\lambda(s)+1}),\\
 \widetilde N_{\lambda,\mu}(x)
 &=\frac{N_{\lambda,\mu}(x)}
 {\prod_{(i,j)\in\lambda}(-\tau^{-1}x q^{j-1}t^{1-i})}.
\end{aligned}
\label{nekdef}
\end{equation}
We confirmed Eq.~\eqref{monic} against Eqs.~\eqref{pieri}, \eqref{norm}, and \eqref{avres} by exact diagonalization of $\mathcal D$, through degree four for $N=2$ and three for $N=3$~\cite{Supplement}.

\emph{Appendix B: Fixed poles and cancellation.}---Write $\equiv$ for equality modulo recorded differences and $\lambda=t/b$. For $m=-1,0,1$ the remaining poles give
\begin{equation}
 J_mF\equiv o_m F+\lambda^m\frac{1-b}{\mathsf u_1}F_{\{\lambda\}},
\end{equation}
where $o_m$ is the coefficient of $z^{-m}$ in $J(z)F/F$ at the origin, with $o_0=\sum_f I_f^{-1}$ and $o_1=0$, and $F_{\{\lambda\}}=FE_1(\lambda)\prod_i(\lambda-w_{1,i})/(\lambda-tw_{1,i})$. Only the first component of the current translates $P_k^{(1)}$, by $(1-q^k)z^{-k}$. This multiplies $E_1(\mu)$ by
\[
 \mathcal C_{11}(x)=\frac{(1-x)(1-\tau x)}{(1-tx)(1-x/q)},\qquad x=\mu/z .
\]
For $\mu=\lambda$ the zero at $z=\lambda$ cancels the original pole and leaves the candidates $t\lambda$ and $\lambda/q$. The pairing of moving poles persists, because $\varphi_\mu(w)=(\mu-w)/(\mu-tw)$ satisfies $\varphi_\mu(qw)/\varphi_\mu(w)=\mathcal C_{11}(\mu/(tw))$. For a partition $\sigma$ with boxes at $\mu_{ij}=\lambda t^{i-1}q^{1-j}$ define
\[
\begin{aligned}
|\sigma\rangle&=F\prod_{\mu\in\sigma}\Bigl[E_1(\mu)\prod_i\varphi_\mu(w_{1,i})\Bigr],\\
\mathfrak B_m|\sigma\rangle&=\sum_{\mu\in A(\sigma)}
\mu^m c_\sigma(\mu)|\sigma+\mu\rangle ,
\end{aligned}
\]
with the residues
\[
 c_\sigma(\mu)=\frac1{\mathsf u_1}\Res_{z=\mu}\,
 \frac{z-t}{z-\lambda}\prod_{\nu\in\sigma}\mathcal C_{11}(\nu/z)\,\frac{\dd z}{z}.
\]
Summing the origin terms over the commutators in Eq.~\eqref{cartan} gives
$\Qop(z)F\equiv\prod_f(1-z/I_f)\,\mathcal D_\partial(z)|\vac\rangle$ with $|\vac\rangle=F$. With $d=\delta/\tau$ the endpoint series satisfies, for $j\ge1$,
\begin{equation}
 [z^j]\mathcal D_\partial(z)|\vac\rangle
 =-\lambda d^{1-j}\mathcal E_j,\qquad
 \mathcal E_j=(\ad_{\mathfrak B_0})^{j-1}\mathfrak B_{-1}|\vac\rangle .
\label{endpoint}
\end{equation}
Every path to $\sigma$ carries the same product of $\mathsf u_1^{-1}(1-t/\mu)$. Absorbing it reduces the residues to the ordinary Macdonald Pieri rule at $(q^{-1},t^{-1})$~\cite{MacdonaldBook}, and both sides of Eq.~\eqref{endpoint} extract the same creation exponential on the auxiliary vacuum. For example, at $N=3$ the two histories in Fig.~\ref{fig:paths}(b) reach $(2,1)$ with the factors $(1-2/t+q)/\lambda$ and $(1-2q+1/t)/\lambda$ times their residues, taking the lower path first, and their sum multiplies the single function $|(2,1)\rangle$.

Write $p(x)=\prod_f(1-I_fx/\delta)=\sum_jp_jx^j$. With $e_{N-j}(\I^{-1})=e_j(\I)/\prod_f I_f$ and $b\prod_fI_f=1$,
\begin{equation}
 H_NF\equiv\frac{b-1}{\delta}F-q\sum_{j=1}^N\tau^jp_j\mathcal E_j .
 \label{Hrem}
\end{equation}
On the matter side $[J_0,\cM]=(1-q)\tau^{N-1}J_{-1}$. Further commutators add an endpoint or translate the linear term of $o_{-1}$, which evolves by an upper triangular matrix $A$ with eigenvalues $\delta/I_f$. By the Cayley--Hamilton theorem $p(A)=0$. The residual source term cancels against $\cM$, and the endpoint contributions have the generating function
$f(u)=\prod_\alpha(I_\alpha-\delta u/\tau)/(I_\alpha-\delta u)$, which obeys $p(1/u)f(u)=\tau^{-N}p(\tau/u)$. With $x=\ad_{\mathfrak B_0}$ this gives
\[
 \sum_{k=1}^N p_k[u^{k-1}]\frac{f(u)}{1-ux}
 =\tau^{-N}\frac{p(\tau x)-1}{x},
\]
which reproduces the coefficients $-q\tau^jp_j$ of Eq.~\eqref{Hrem}. The constants agree because inverse screening coordinates cancel between adjacent layers. Hence all terms that are not total differences cancel, which proves Eq.~\eqref{ward}.
\end{document}